\documentclass[aps,prd,reprint,superscriptaddress,
amsmath,amssymb]{revtex4-2}

\usepackage[colorlinks=true,allcolors=blue]{hyperref}
\usepackage{orcidlink}
\usepackage{tikz}
\hypersetup{pdfauthor={Adolfo Cisterna},pdftitle={A static black hole in a five-dimensional magnetic Bertotti--Robinson background}}

\begin{document}

\title{A static black hole in a five-dimensional magnetic Bertotti--Robinson background}

\author{Adolfo Cisterna\,\orcidlink{0000-0002-6949-7882}}
\email{adolfo.cisterna.r@mail.pucv.cl}
\affiliation{Sede Esmeralda, Universidad de Tarapac\'a, Avenida Luis Emilio Recabarren 2477, Iquique, Chile}

\begin{abstract}
Here we construct an exact static black hole immersed in a
magnetic Bertotti--Robinson universe in five-dimensional
Einstein--Maxwell theory. The key ingredient is the choice
of a singular Ricci-flat seed admitting a warped foliation
by three-dimensional anti-de Sitter spacetimes. While a
magnetic Harrison transformation acting on Minkowski
spacetime generates the Melvin universe, its action on
this seed allows the warp factor to be cancelled, yielding
the homogeneous $\mathrm{AdS}_3\times S^2$ geometry of
the magnetic Bertotti--Robinson universe. A black hole
is incorporated into the vacuum seed prior to magnetisation
by means of the generalised Weyl formalism. The magnetic
transformation removes the naked curvature singularity,
replacing it with a regular symmetry axis. Remarkably,
the requirement of axis regularity precisely selects
the magnetic field strength that yields the
Bertotti--Robinson background. The resulting spacetime
possesses a smooth, nondegenerate Killing horizon of
spherical topology and is asymptotically locally
$\mathrm{AdS}_3\times S^2$. Magnetisation deforms the
intrinsic horizon geometry while preserving its area
and surface gravity. The Schwarzschild--Tangherlini
solution is recovered in the limit of vanishing
magnetic field. A particularly striking feature of
our construction concerns the global structure of
the resulting spacetime. The known analytic extensions of the
four-dimensional Schwarzschild--Bertotti--Robinson
and Kerr--Bertotti--Robinson geometries reveal,
respectively, a naked curvature singularity at the
antipodal pole of the magnetic two-sphere and a
naked ring singularity. Our static five-dimensional
construction naturally resolves
the antipodal singularity through the presence of
an additional rotational Killing direction, yielding
a spacetime with a completely regular domain of
outer communication and a curvature singularity
hidden behind the event horizon.
\end{abstract}

\maketitle

\section{Introduction}
\label{sec:introduction}

The study of black holes immersed in external magnetic fields
provides a natural framework in which to investigate the
interplay between gravitation and electromagnetism beyond
the test-field approximation. Two particularly distinguished
solutions of the Einstein--Maxwell equations describing
self-gravitating magnetic fields are the Melvin
\cite{Melvin1964} and Bertotti--Robinson (BR)
\cite{Bertotti1959,Robinson1959} universes. In the former,
the magnetic field is concentrated around the symmetry axis
and its magnitude decreases with the transverse distance.
The latter, on the other hand, describes a genuinely
homogeneous electromagnetic field supporting the direct
product geometry $\mathrm{AdS}_2\times S^2$, with both
factors sharing the same curvature radius. Since the
same magnetic flux threads successive two-spheres of
equal area, the field strength does not decay. Moreover,
the magnetic tension along the field lines equals the
energy density in magnitude. The combination
$\rho+p_{\parallel}$ that governs the Ricci focusing
of light rays travelling along the field lines therefore
vanishes. This geometry
is conformally flat everywhere and arises naturally in
the near-horizon limit of the extremal Reissner--Nordstr\"om
black hole. It also plays an important role in string theory,
where it admits embeddings as the near-horizon geometry
of intersecting brane configurations
\cite{Sorokin:2011rr}.

While black holes immersed in the Melvin universe have been
extensively investigated since the pioneering work of
Ernst \cite{Ernst1976}, their counterparts in the BR
universe have received considerably less attention.
The first exact solution describing a Schwarzschild black
hole immersed in a BR magnetic field was obtained by
Alekseev and Garc\'ia \cite{AlekseevGarcia1996}.
A particularly appealing feature of this construction
is that its connection with the BR universe extends
beyond the local asymptotic geometry. In the absence
of conical defects, the spacetime retains the two
asymptotic regions and the compact spherical sections
characteristic of the BR background
\cite{OrtaggioAstorino2018}.

More recently, the discovery of an exact family of
algebraically special solutions describing rotating
black holes in a uniform electromagnetic field
\cite{KerrBR2025} has revived interest in the subject.
These solutions, commonly referred to as
Kerr--Bertotti--Robinson black holes, recover the Kerr
geometry in the absence of the external field and
locally reduce to the BR universe in the vanishing-mass
limit. Their discovery has prompted renewed investigations
into the construction, physical interpretation and global
structure of black holes in BR backgrounds \cite{Ma:2026gdn,Ma:2026ima,Herdeiro:2026jem,Furugori:2026qbb,
Ma:2026rro,Furugori:2026pdt,Hu:2026slp,Zhang:2026myb,Hassanabadi:2026fzz,Yan:2026ocf,Wang:2026fdj}.

In higher dimensions, the distinction between electric
and magnetic BR universes becomes particularly relevant.
In four dimensions, electromagnetic duality allows one
to interchange electric and magnetic configurations
without modifying the underlying geometry. In arbitrary
dimension $D>4$, however, the Hodge dual of the Maxwell
two-form is a $(D-2)$-form, and the two configurations
become geometrically inequivalent. The electric BR
universe is described by the direct product
$\mathrm{AdS}_2\times S^{D-2}$ and arises naturally
as the near-horizon geometry of the extremal
Reissner--Nordstr\"om--Tangherlini black hole
\cite{Cardoso:2004uz}. Its magnetic counterpart is
instead described by $\mathrm{AdS}_{D-2}\times S^2$,
with the magnetic flux threading the two-sphere.
In five dimensions, the latter geometry also arises
in the near-horizon limit of extremal magnetic black
strings~\cite{Bouchareb:2014}.

An additional distinction from the four-dimensional
case concerns the conformal properties of these
backgrounds. In the absence of a cosmological constant,
the Einstein--Maxwell equations fix the ratio between
the curvature radii of the two factors according to
$R_{S^{D-2}}=(D-3)L_{\mathrm{AdS}_2}$ in the electric
case and $L_{\mathrm{AdS}_{D-2}}=(D-3)R_{S^2}$ in the
magnetic one. Consequently, the equality of the
curvature radii required for conformal
flatness~\cite{Dorn:2003} is recovered only in four
dimensions. Both generalisations nevertheless retain
the homogeneity and local symmetry of the original
BR universe, together with the covariant constancy
of the electromagnetic field.

The construction of higher-dimensional black holes
immersed in external magnetic fields has been
successfully addressed in the context of the Melvin
universe. In particular, a higher-dimensional analogue
of the magnetic Harrison transformation allows one
to magnetise the Schwarzschild--Tangherlini solution,
as well as certain rotating black holes and black
rings~\cite{Ortaggio:2004}. The asymptotic behaviour
of the resulting spacetimes can be understood directly
from the action of this transformation on the
underlying vacuum background. Indeed, since the
magnetic Harrison transformation maps Minkowski
spacetime into the Melvin universe, its application
to an asymptotically flat vacuum black hole naturally
leads to Melvin asymptotics. This observation raises
the question of whether a suitable choice of vacuum
seed could allow the same transformation to generate
a black hole immersed in a magnetic BR universe.

Here we address this question in five-dimensional
Einstein--Maxwell theory. The starting point is a
singular Ricci-flat geometry admitting a warped
foliation by three-dimensional anti-de Sitter
spacetimes. Its particular form allows the magnetic
Harrison transformation to compensate for the warp
factor, recovering the direct product geometry of
the magnetic BR universe. Using the generalised Weyl
formalism~\cite{Emparan:2001wk}, we first incorporate
a black hole into this vacuum background and
subsequently perform the magnetisation. Remarkably,
the magnetic field strength required to remove the
naked curvature singularity and ensure the simultaneous
regularity of the symmetry axes coincides precisely
with that required to recover the homogeneous BR
background in the absence of the black hole.
The resulting solution describes a static black hole
with a regular horizon of spherical topology and
asymptotically locally $\mathrm{AdS}_3\times S^2$
geometry.

More generally, the mechanism underlying this
construction applies in arbitrary spacetime
dimension. A family of singular Ricci-flat
geometries admitting a warped foliation by
$(D-2)$-dimensional anti-de Sitter spacetimes
can be mapped into the corresponding homogeneous
magnetic BR universes by a suitable choice of
the Harrison parameter.

The same prescription applies in four dimensions.
Starting from the corresponding singular vacuum
background, we introduce a Schwarzschild rod and
apply a magnetic Harrison transformation to recover
the balanced Alekseev--Garc\'ia solution. This geometry
also describes the appropriately extended static
limit of the Kerr--BR family
\cite{Astorino:2026,ZhouEtAl2026,Hong:2026}.
While the intermediate vacuum geometry has previously
been obtained by removing the electromagnetic field
from known electrovacuum solutions
\cite{Barrientos:2026,MaLu:2026}, the present procedure
allows us to construct the vacuum seed directly,
without prior knowledge of the final black-hole
geometry.

An important difference between the four- and
five-dimensional constructions concerns their global
structure. In four dimensions, the analytic extension
of the static Kerr--BR spacetime reveals the same
antipodal naked curvature singularity as the balanced
Alekseev--Garc\'ia solution
\cite{OrtaggioAstorino2018,Ovcharenko:2026ooh,ZhouEtAl2026}.
In the rotating case, continuation across the apparent
radial infinity of the Kerr--BR geometry exposes a
ring singularity visible from the original exterior
with no intervening horizon
\cite{Zhou:2026tkm,Zhou:2026fvj,ZhouEtAl2026}.
In our static five-dimensional solution, the additional
rotational Killing vector
allows for a qualitatively different axis structure.
The antipodal region closes off smoothly at the
intersection of two regular rotational axes. As we
shall demonstrate, the analytically extended solution
is free of naked singularities, with the
curvature singularity lying behind the event horizon.

The remainder of this paper is organised as follows.
In Sec.~\ref{sec:seed}, we derive the singular
Ricci-flat background in arbitrary dimensions and
construct the five-dimensional vacuum black hole
seed using the generalised Weyl formalism.
In Sec.~\ref{sec:magnetisation}, we introduce the
magnetic Harrison transformation and obtain the
exact black hole solution by imposing regularity
of the symmetry axes.
Section~\ref{sec:geometry} is devoted to the
geometrical and physical properties of the solution,
including its horizon geometry, magnetic flux,
asymptotic behaviour, global extension and limiting
cases. Finally, in Sec.~\ref{sec:conclusions}, we
illustrate the construction in four dimensions,
compare the global structure of the four- and
five-dimensional solutions and discuss possible
extensions.

\section{Construction of the vacuum seed}
\label{sec:seed}

The choice of vacuum background is guided by the geometry
we wish to recover upon magnetisation. In the magnetic BR
universe the field threads a two-sphere, while the remaining
$D-2$ directions span an anti-de Sitter spacetime. An axial
Harrison transformation rescales the metric transverse to
the magnetising Killing vector by a common factor
\cite{Ortaggio:2004}. It is therefore natural to ask whether
vacuum gravity admits a warped product in which this
rescaling can compensate for the warp factor of the
anti-de Sitter sector.

\subsection{The singular Ricci-flat background}
\label{sec:background}

Consider, in $D\geq4$ dimensions, the line element
\begin{equation}
 ds_0^2=u^2\gamma_{ab}dx^a dx^b
 +\frac{du^2}{f(u)}+e^{2\delta(u)}f(u)d\chi^2 ,
 \label{eq:background-ansatz}
\end{equation}
where $\gamma_{ab}$ denotes the metric of unit-radius
$\mathrm{AdS}_{D-2}$, which in global coordinates reads
\begin{equation}
 \gamma_{ab}dx^a dx^b=
 -\cosh^2\eta\,d\tau^2+d\eta^2
 +\sinh^2\eta\,d\Omega_{D-4}^2 ,
\end{equation}
with $\tau\in\mathbb{R}$, $\eta\in[0,\infty)$ and
$d\Omega_{D-4}^2$ the line element of the unit
$(D-4)$-sphere. For $D=4$, the angular sector is
absent and $\eta\in\mathbb{R}$. The coordinates
$(u,\chi)$ parametrise a two-dimensional Riemannian
space, with $\chi$ an azimuthal coordinate and $u$
a transverse coordinate controlling the curvature
radius of the anti-de Sitter sections. While $\eta$
parametrises the noncompact radial direction of the
spacetime, $u$ plays a role analogous to that of a
polar coordinate, restricted to an interval in which
$f(u)>0$. This interpretation will become manifest
upon magnetisation, when the transverse geometry
becomes a round two-sphere and $u$ can be expressed
in terms of its standard polar angle. The range of
$u$ and the periodicity of $\chi$ will be determined
below by the vacuum field equations and regularity
conditions, respectively.
 
The difference between the radial and angular
components of the vacuum equations gives
\begin{equation}
 R^u{}_u-R^\chi{}_\chi
 =\frac{D-2}{u}f\delta'=0 ,
\end{equation}
where a prime denotes differentiation with respect to $u$.
A constant rescaling of $\chi$ then sets $\delta=0$.
The equations along the anti-de Sitter directions reduce to
\begin{equation}
 uf'+(D-3)(f+1)=0 .
\end{equation}
The solution satisfying $f>0$ is
\begin{equation}
 f(u)=\left(\frac{L}{u}\right)^{D-3}-1 ,
 \qquad 0<u<L ,
 \label{eq:background-f}
\end{equation}
where $L>0$. The remaining equation,
$uf''+(D-2)f'=0$, is identically satisfied.
The full spacetime is thus Ricci-flat despite the negative
curvature of its Lorentzian sections.

The two endpoints of the radial interval have quite
different geometrical properties. Near $u=L$, introducing
$s^2=4L(L-u)/(D-3)$ gives, to leading order,
\begin{equation}
 \frac{du^2}{f}+f\,d\chi^2
 \simeq ds^2+\frac{(D-3)^2}{4L^2}s^2d\chi^2 .
\end{equation}
The circle closes smoothly provided that
$\Delta\chi=4\pi L/(D-3)$. We shall therefore use the
angular coordinate $\phi=(D-3)\chi/(2L)$ of period $2\pi$.
At the opposite endpoint the Kretschmann scalar
\begin{equation}
 R_{ABCD}R^{ABCD}=
 \frac{(D-1)(D-2)^2(D-3)}{u^4}
 \left(\frac{L}{u}\right)^{2(D-3)}
 \label{eq:background-K}
\end{equation}
diverges. Radial null geodesics through the centre of the
anti-de Sitter sections obey
$\lvert d\tau/du\rvert=1/(u\sqrt{f})$, where $\tau$ is
global anti-de Sitter time. The integral converges at
$u=0$, and light signals from arbitrarily close to the
singularity can reach the regular static region.

The behaviour of the axial Killing vector near this
singularity will be central to the construction. Its
squared norm,
\begin{equation}
 g_{\phi\phi}^{(0)}=\frac{4L^2}{(D-3)^2}
 \left[\left(\frac{L}{u}\right)^{D-3}-1\right],
 \label{eq:background-axial}
\end{equation}
diverges precisely where the warp factor $u^2$ vanishes.
We shall return to this relation in
Sec.~\ref{sec:magnetisation}.

\subsection{Horizon insertion in generalised Weyl coordinates}
\label{sec:weyl}

The generalised Weyl construction in $D$ dimensions
requires $D-2$ mutually orthogonal commuting Killing
vectors~\cite{Emparan:2001wk}. In five dimensions the
background supplies precisely the three we need. To see
this, write
\begin{equation}
 \gamma_{ab}dx^a dx^b=-\cosh^2\eta\,d\tau^2
 +d\eta^2+\sinh^2\eta\,d\psi^2 .
\end{equation}
We take $\tau\in\mathbb{R}$, $\eta\geq0$ and initially
assign $\psi$ period $2\pi$. Setting $t=L\tau$ and
$L^2=2d$, the Killing vectors are $\partial_t$,
$\partial_\psi$ and $\partial_\phi$.

In canonical coordinates the vacuum metric takes the form
\begin{align}
 ds_{\rm vac}^2={}&-e^{2U_t}dt^2+e^{2U_\psi}d\psi^2
 +e^{2U_\phi}d\phi^2 \notag\\
 &+e^{2\nu}(d\rho^2+dz^2),
 \label{eq:weyl-ansatz}
\end{align}
where the potentials $U_i$, $i\in\{t,\psi,\phi\}$,
satisfy
\begin{equation}
 \left(\partial_\rho^2+\frac1\rho\partial_\rho
 +\partial_z^2\right)U_i=0,\qquad
 \sum_i U_i=\ln\rho .
 \label{eq:weyl-potentials}
\end{equation}
The remaining metric function follows by quadratures,
\begin{align}
 \nu_{,\rho}&=-\frac{1}{2\rho}
 +\frac{\rho}{2}\sum_i
 \left[(U_{i,\rho})^2-(U_{i,z})^2\right],\notag\\
 \nu_{,z}&=\rho\sum_i U_{i,\rho}U_{i,z}.
 \label{eq:weyl-base}
\end{align}

For the background~\eqref{eq:background-ansatz} we
obtain $\rho$ from $\rho^2=-g_{tt}g_{\psi\psi}g_{\phi\phi}$.
Choosing $z$ as the harmonic conjugate of $\rho$ on
the two-dimensional orbit space gives
\begin{align}
 \rho&=\tfrac12 u\sqrt{2d-u^2}\sinh(2\eta),\notag\\
 z&=\tfrac12(u^2-d)\cosh(2\eta)-\tfrac d2 .
 \label{eq:weyl-transformation}
\end{align}
The singularity at $u=0$ occupies the interval $z<-d$
on the boundary $\rho=0$. The axis of $\partial_\psi$
extends over $-d<z<0$, while that of $\partial_\phi$
occupies $z>0$. The latter two intervals meet at the
regular point $u=L$, $\eta=0$.

\begin{figure}[htbp]
\centering
\begin{tikzpicture}[
  x=0.01\columnwidth,y=1cm,font=\small,
  axis/.style={line width=1.15pt},
  singular/.style={line width=1.15pt,densely dashed},
  horizon/.style={line width=3pt,blue!55!black},
  endpoint/.style={circle,fill=black,inner sep=1.45pt}
]

\foreach \Y/\Title in {
  0/Vacuum background,
  -1.90/Vacuum black hole}{
  \begin{scope}[yshift=\Y cm]

    \node[anchor=center,font=\small\bfseries]
      at (47.5,0.83) {\Title};

    \draw[singular,<-] (1,0) -- (27,0)
      node[midway,above=2pt] {Singularity};

    \draw[axis] (27,0) -- (49,0)
      node[midway,above=2pt] {$\partial_\psi$};

    \node[endpoint,label=below:$-d$]
      at (27,0) {};

    \node[endpoint,label=below:$0$]
      at (49,0) {};

    \node[right] at (94,0) {$z$};

  \end{scope}
}

\draw[axis,->] (49,0) -- (94,0)
  node[midway,above=2pt] {$\partial_\phi$};

\draw[horizon] (49,-1.90) -- (71,-1.90)
  node[midway,above=2pt,black] {$\partial_t$};

\draw[axis,->] (71,-1.90) -- (94,-1.90)
  node[midway,above=2pt] {$\partial_\phi$};

\node[endpoint,label=below:$\ell$]
  at (71,-1.90) {};

\end{tikzpicture}

\caption{Rod structure on $\rho=0$ before (top) and after
(bottom) the insertion of the horizon. The thick segment
$0<z<\ell$ replaces part of the $\phi$-axis. The dashed
half-line $z<-d$ denotes the curvature singularity of
both vacuum geometries.}
\label{fig:vacuum-rods}
\end{figure}
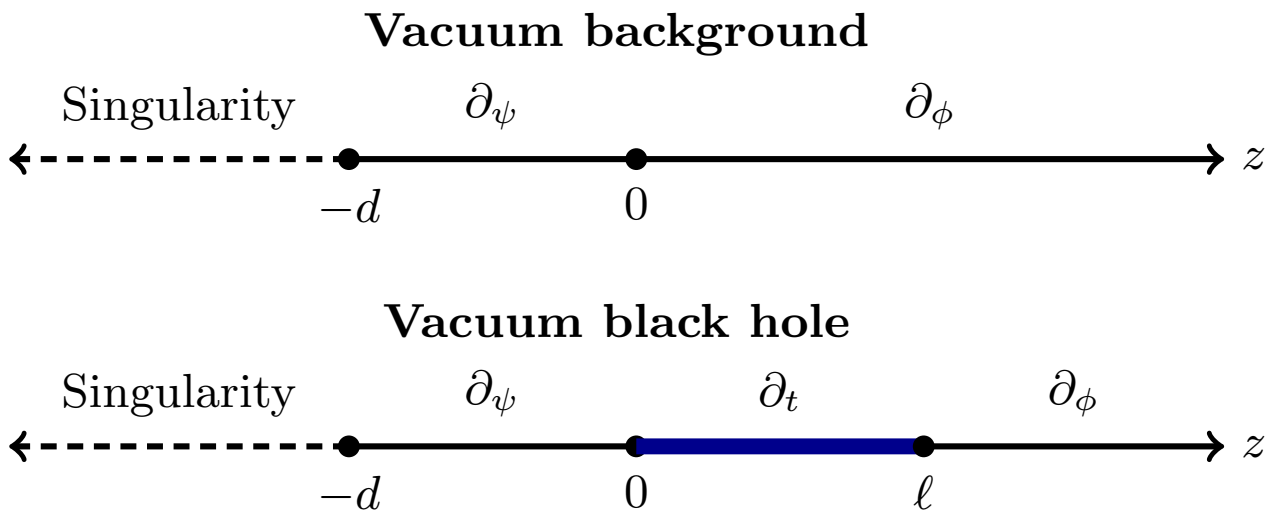

To introduce a spherical horizon we replace the interval
$0<z<\ell$ of the $\phi$-axis by a timelike rod, where
$\ell>0$. This places the horizon between two axes
generated by distinct rotational Killing vectors.
Figure~\ref{fig:vacuum-rods} illustrates this change in
the rod structure.

Let $(z_1,z_2,z_3)=(-d,0,\ell)$ and define
\begin{align}
 R_i&=\sqrt{\rho^2+(z-z_i)^2},\qquad
 \mu_i=R_i-(z-z_i),\notag\\
 H_{ij}&=\rho^2+\mu_i\mu_j .
 \label{eq:weyl-functions}
\end{align}
In this notation the background potentials read
\begin{align}
 e^{2U_t^{(0)}}&=\frac{\rho^2}{2d\mu_1},\qquad
 e^{2U_\psi^{(0)}}=\frac{\rho^2}{\mu_2},\notag\\
 e^{2U_\phi^{(0)}}&=\frac{2d\mu_1\mu_2}{\rho^2}.
 \label{eq:background-potentials}
\end{align}
The harmonic potential of the finite rod is
\begin{equation}
 h=-\frac12\int_0^\ell
 \frac{dz'}{\sqrt{\rho^2+(z-z')^2}}
 =\frac12\ln\frac{\mu_2}{\mu_3}.
 \label{eq:finite-rod}
\end{equation}
Along its interior $h=\ln\rho+O(1)$ as $\rho\to0$.
Adding $h$ to $U_t^{(0)}$ thus produces a quadratic
zero of the lapse squared. Subtracting the same potential
from $U_\phi^{(0)}$ removes the corresponding axis segment
and preserves the constraint~\eqref{eq:weyl-potentials}.
Explicitly,
\begin{align}
 U_t&=U_t^{(0)}+h,\qquad U_\psi=U_\psi^{(0)},\notag\\
 U_\phi&=U_\phi^{(0)}-h .
\end{align}

Integrating~\eqref{eq:weyl-base} then gives the vacuum seed
\begin{align}
 ds_{\rm vac}^2={}&-\frac{\mu_2}{2dW}dt^2
 +\frac{\rho^2}{\mu_2}d\psi^2+2dW\,d\phi^2\notag\\
 &+N(d\rho^2+dz^2),
 \label{eq:vacuum-seed}\\
 W={}&\frac{\mu_1\mu_3}{\rho^2},\qquad
 N=\frac{2d\rho^2\mu_1\mu_3H_{12}H_{23}}
 {H_{11}H_{22}H_{33}H_{13}^2}.
 \label{eq:vacuum-functions}
\end{align}
The integration constant fixes the period of $\phi$ to
$2\pi$ on $z>\ell$. Regularity of the adjacent axes
requires
\begin{equation}
 \Delta\phi=2\pi,\qquad
 \Delta\psi=2\pi\frac{d}{d+\ell}.
 \label{eq:seed-periods}
\end{equation}
In particular, the insertion of the horizon changes the
period of $\psi$ even though its Weyl potential is
unchanged. This follows from the change in the transverse
metric function $N$.

On $0<z<\ell$, the Killing vector $\partial_t$ generates
a nondegenerate horizon of constant surface gravity
\begin{equation}
 \kappa^2=\lim_{\rho\to0}
 \frac{-g_{tt}}{\rho^2 g_{\rho\rho}}
 =\frac{(d+\ell)^2}{2d^2\ell}.
 \label{eq:seed-kappa}
\end{equation}
With the periods~\eqref{eq:seed-periods}, the $\psi$-
and $\phi$-circles close smoothly at $z=0$ and $z=\ell$,
respectively, giving the horizon cross section the
topology of $S^3$. As $\ell\to0$, the two endpoints
coalesce and the original vacuum background is recovered.
For finite $\ell$, the curvature singularity on $z<-d$
remains exposed. We next examine how magnetisation
alters this part of the geometry.

\section{The magnetised black hole}
\label{sec:magnetisation}

We now magnetise the vacuum seed~\eqref{eq:vacuum-seed}
along $\partial_\phi$. The norm of this Killing vector
vanishes on $z>\ell$ and diverges on $z<-d$. As we shall
see, both intervals become fixed-point sets of the same
axial Killing vector after magnetisation. The requirement
that a single angular identification render both axes
regular will determine the strength of the magnetic field.

\subsection{The magnetic Harrison transformation}
\label{sec:harrison}

We work with the $D$-dimensional Einstein--Maxwell action
\begin{equation}
 I=\frac{1}{16\pi G_D}\int d^D x\,\sqrt{-g}
 \left(R-F_{AB}F^{AB}\right),
 \qquad F=dA .
 \label{eq:EM-action}
\end{equation}
Consider a Ricci-flat metric admitting a
hypersurface-orthogonal spacelike Killing vector
$\partial_\phi$, written as
\begin{equation}
 ds_{\rm vac}^2=d\bar s^2+X^2d\phi^2 ,
\end{equation}
where $X$ denotes the norm of the axial Killing
vector $\xi=\partial_\phi$, namely
$X^2=g_{\mu\nu}^{(0)}\xi^\mu\xi^\nu
=g_{\phi\phi}^{(0)}$, and both $X$ and the
transverse metric $d\bar s^2$ are independent
of $\phi$. In the normalisation of
Eq.~\eqref{eq:EM-action}, the magnetic Harrison
transformation~\cite{Ortaggio:2004} yields
\begin{align}
 ds_B^2&=\Lambda_B^{2/(D-3)}d\bar s^2
 +\frac{X^2}{\Lambda_B^2}d\phi^2 ,
 \label{eq:Harrison-metric}\\
 A_B&=\frac{BX^2}{2\Lambda_B}\,d\phi,\qquad
 \Lambda_B=1+\frac{D-3}{2(D-2)}B^2X^2 .
 \label{eq:Harrison-potential}
\end{align}

To understand the role of the vacuum seed, let us first
apply this transformation to the background of
Sec.~\ref{sec:background}. Substituting
Eq.~\eqref{eq:background-axial} into
Eq.~\eqref{eq:Harrison-potential} gives
\begin{equation}
 \Lambda_B=1-\alpha+\alpha\left(\frac Lu\right)^{D-3},
 \qquad
 \alpha=\frac{2B^2L^2}{(D-2)(D-3)} .
 \label{eq:alpha-BR}
\end{equation}
The squared curvature radius of the anti-de Sitter
sections of the transformed metric is therefore
\begin{equation}
 u^2\Lambda_B^{2/(D-3)}
 =\left[(1-\alpha)u^{D-3}
 +\alpha L^{D-3}\right]^{2/(D-3)} .
 \label{eq:warp-cancellation}
\end{equation}
It becomes independent of $u$ precisely when $\alpha=1$.
For this value, the change of coordinates
\begin{equation}
 \left(\frac uL\right)^{D-3}
 =\frac{1+\cos\theta}{2},\qquad
 0\leq\theta\leq\pi ,
 \label{eq:BR-polar}
\end{equation}
brings the magnetised background to the form
\begin{align}
 ds_{\rm BR}^2={}&L^2\gamma_{ab}dx^a dx^b
 \notag\\
 &+\frac{L^2}{(D-3)^2}
 (d\theta^2+\sin^2\theta\,d\phi^2),
 \label{eq:BR-D}\\
 F_{\rm BR}={}&\frac{BL^2}{(D-3)^2}
 \sin\theta\,d\theta\wedge d\phi .
 \label{eq:BR-D-field}
\end{align}
We thus recover the magnetic BR universe in arbitrary
dimension. The regular endpoint $u=L$ and the curvature
singularity at $u=0$ of the vacuum background now
correspond to the north and south poles of the same round
two-sphere. Its radius is $L/(D-3)$, in agreement with
the ratio of curvature radii discussed in
Sec.~\ref{sec:introduction}.

\subsection{Resolution of the singularity and axis regularity}
\label{sec:axis-regularity}

We now return to the five-dimensional vacuum black hole
and leave $B$ arbitrary. Since $X^2=2dW$ and $L^2=2d$,
the transformation gives
\begin{align}
 ds_B^2={}&\Lambda_B\left[
 -\frac{\mu_2}{2dW}dt^2+\frac{\rho^2}{\mu_2}d\psi^2
 +N(d\rho^2+dz^2)\right]\notag\\
 &+\frac{2dW}{\Lambda_B^2}d\phi^2 ,
 \label{eq:magnetised-arbitrary}\\
 A_B={}&\frac{d\,B\,W}{\Lambda_B}\,\mathrm{d}\phi,\qquad
 \Lambda_B=1+\alpha W,\qquad
 \alpha=\frac{2dB^2}{3},
 \label{eq:magnetised-arbitrary-A}
\end{align}
where $W$ and $N$ are given in
Eq.~\eqref{eq:vacuum-functions}. The horizon introduces
a second length scale through $\ell$. It is therefore
important to establish whether the value of $B$ selected
by the homogeneous background remains compatible with
regularity for finite $\ell$.

On the interval $z<-d$, let $a=-z-d$, $b=-z$ and
$c=\ell-z$, all of which are positive. As $\rho\to0$
at fixed $z$, the vacuum functions behave as
\begin{equation}
 \mu_2\sim 2b,\qquad W\sim\frac{4ac}{\rho^2},
 \qquad N\sim\frac{d\,\rho^2}{8a^2c^2}.
\end{equation}
For any nonzero $B$, the divergence of $\Lambda_B$
compensates for the vanishing of the transverse metric
coefficients. In particular,
\begin{align}
 g_{tt}&\longrightarrow-\frac{\alpha b}{d},
 &g_{\psi\psi}&\longrightarrow\frac{2\alpha ac}{b},
 \notag\\
 g_{\rho\rho}=g_{zz}&\longrightarrow\frac{\alpha d}{2ac},
 &g_{\phi\phi}&\sim\frac{d\,\rho^2}{2\alpha^2 ac}.
 \label{eq:repaired-axis}
\end{align}
The singular interval has thus become an axis of
$\partial_\phi$, possibly carrying a conical defect.
Elementary flatness requires
\begin{equation}
 \Delta\phi_-=
 2\pi\lim_{\rho\to0}
 \sqrt{\frac{\rho^2g_{\rho\rho}}{g_{\phi\phi}}}
 =2\pi\alpha^{3/2}.
 \label{eq:left-period}
\end{equation}
On the opposite interval $z>\ell$, $W$ vanishes and
$\Lambda_B\to1$, so that $\Delta\phi_+=2\pi$.
Both components of the axis are regular under a common
identification if and only if
\begin{equation}
 \alpha=1,\qquad B^2=\frac{3}{2d}.
 \label{eq:regular-B}
\end{equation}
All dependence on $\ell$ cancels from the regularity
condition. The two axes select precisely the field strength
that removes the warp factor in Eq.~\eqref{eq:warp-cancellation}.
On $-d<z<0$ the Harrison factor multiplies
$g_{\psi\psi}$ and $g_{\rho\rho}$ equally, leaving
the period of $\psi$ in Eq.~\eqref{eq:seed-periods}
unchanged.

Choosing $B>0$ to fix the magnetic orientation, we obtain
\begin{align}
 ds^2={}&(1+W)\left[-\frac{\mu_2}{2dW}dt^2
 +\frac{\rho^2}{\mu_2}d\psi^2\right.\notag\\
 &\left.\hspace{12mm}+N(d\rho^2+dz^2)\right]
 +\frac{2dW}{(1+W)^2}d\phi^2 ,
 \label{eq:BR-black-hole}\\
 A={}&\sqrt{\frac{3d}{2}}\frac{W}{1+W}\,d\phi,\qquad
 F=\sqrt{\frac{3d}{2}}
 \frac{\mathrm{d}W\wedge d\phi}{(1+W)^2}.
 \label{eq:BR-black-hole-field}
\end{align}
The potential in Eq.~\eqref{eq:BR-black-hole-field}
is regular on $z>\ell$. On $z<-d$ we use the gauge
$A_-=A-\sqrt{3d/2}\,d\phi$, for which the azimuthal
component vanishes quadratically in $\rho$.

\begin{figure}[htbp]
\centering
\begin{tikzpicture}[
 x=0.01\columnwidth,y=1cm,font=\small,
 axis/.style={line width=1.15pt},
 endpoint/.style={circle,fill=black,inner sep=1.45pt}]

 \draw[axis,<-] (1,0) -- (27,0)
   node[midway,above=2pt] {$\partial_\phi$};

 \draw[axis] (27,0) -- (49,0)
   node[midway,above=2pt] {$\partial_\psi$};

 \draw[line width=3pt,blue!55!black] (49,0) -- (71,0)
   node[midway,above=2pt,black] {$\partial_t$};

 \draw[axis,->] (71,0) -- (94,0)
   node[midway,above=2pt] {$\partial_\phi$};

 \node[endpoint,label=below:$-d$] at (27,0) {};
 \node[endpoint,label=below:$0$] at (49,0) {};
 \node[endpoint,label=below:$\ell$] at (71,0) {};
 \node[right] at (94,0) {$z$};

\end{tikzpicture}
\caption{Rod structure of the magnetised black hole.
The singular half-line $z<-d$ in
Fig.~\ref{fig:vacuum-rods} has become a regular
$\phi$-axis. The horizon still occupies $0<z<\ell$.}
\label{fig:magnetic-rods}
\end{figure}
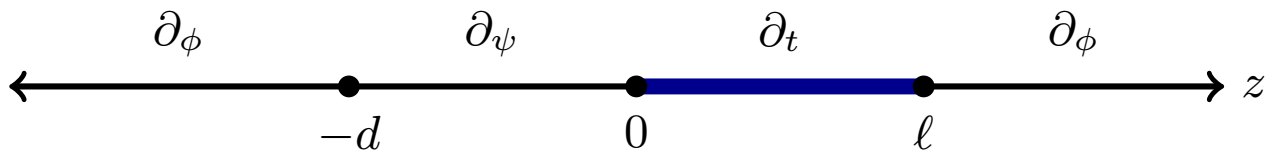

It remains to examine the point $z=-d$, where the new
$\phi$-axis meets the $\psi$-axis. Introducing
\begin{align}
 \rho&=\epsilon\sin(2\vartheta),\qquad
 z+d=\epsilon\cos(2\vartheta),\notag\\
 R^2&=\frac{2d\epsilon}{d+\ell},\qquad
 \widehat\psi=\frac{d+\ell}{d}\psi ,
\end{align}
we find, to leading order near $R=0$,
\begin{align}
 ds^2\simeq{}&-dt^2+dR^2+R^2\big(
 d\vartheta^2+\cos^2\vartheta\,d\phi^2\notag\\
 &\hspace{32mm}+\sin^2\vartheta\,d\widehat\psi^2\big).
\end{align}
The gauge potential in the southern patch behaves as
\begin{equation}
 A_-=-\sqrt{\frac{3}{8d}}\,R^2\cos^2\vartheta\,d\phi
 +O(R^4)\,d\phi .
\end{equation}
The two polar radii are $R\cos\vartheta$ and
$R\sin\vartheta$, with both angles of period $2\pi$.
The metric coefficients in these polar planes are
analytic in the squared radii after the explicit polar
factors are extracted. Together with elementary flatness
on both axes, this ensures that the metric and gauge
field extend smoothly across their common origin.
As shown in Fig.~\ref{fig:magnetic-rods}, the horizon
rod remains bounded by the $\psi$- and $\phi$-axes,
preserving its spherical topology.

\section{Geometry and limiting cases}
\label{sec:geometry}

Although generalised Weyl coordinates are particularly
convenient for constructing the solution and analysing
its rod structure, a different parametrisation proves
more suitable for investigating its geometrical and
physical properties. To this end, we introduce coordinates
adapted to the endpoints of the horizon rod, namely,
$z=0$ and $z=\ell$, through the transformation
\begin{align}
 \rho&=\frac{1}{2}r\sqrt{r^2-2\ell}
 \sin(2\theta),\notag\\
 z&=\frac{1}{2}(r^2-\ell)\cos(2\theta)
 +\frac{\ell}{2},
 \label{eq:spheroidal-transformation}
\end{align}
where the domain of outer communication is covered by
\begin{equation}
 \sqrt{2\ell}<r<\infty,\qquad
 0\leq\theta\leq\frac{\pi}{2}.
 \label{eq:spheroidal-ranges}
\end{equation}
The horizon rod is thus mapped onto the hypersurface
$r=r_H=\sqrt{2\ell}$, along which
$z=\ell\cos^2\theta$.

Before writing the solution in these coordinates, it is
instructive to examine how the remaining rods in
Fig.~\ref{fig:magnetic-rods} are represented. At
$\theta=0$, we have $z=r^2/2$, so that this boundary
covers the entire semi-infinite $\phi$-axis extending
from the upper endpoint of the horizon to infinity.
On the other hand, at $\theta=\pi/2$, we have
$z=\ell-r^2/2$. Consequently, as $r$ increases from
the horizon, we first traverse the finite $\psi$-axis
until reaching the turning point $z=-d$, beyond which
the semi-infinite $\phi$-axis extends to infinity.

The turning point $z=-d$ thus lies at
$\theta=\pi/2$ and
\begin{equation}
 r_0=\sqrt{2(d+\ell)}.
 \label{eq:turning-radius}
\end{equation}
Table~\ref{tab:rod-spheroidal} summarises the
correspondence between the coordinate boundaries
and the four rods on the Weyl axis.

\begin{table}[htbp]
\caption{Rod structure in $(r,\theta)$ coordinates.
The turning point at $r=r_0$ separates the two
axes along $\theta=\pi/2$.}
\label{tab:rod-spheroidal}
\centering
\setlength{\tabcolsep}{2pt}
\renewcommand{\arraystretch}{1.22}
\begin{ruledtabular}
\begin{tabular}{cccc}
Boundary & Range & Weyl interval & Rod direction \\
\hline
$\theta=0$ & $r_H<r<\infty$ & $\ell<z<\infty$ & $\partial_\phi$ \\
$r=r_H$ & $0<\theta<\pi/2$ & $0<z<\ell$ & $\partial_t$ \\
$\theta=\pi/2$ & $r_H<r<r_0$ & $-d<z<0$ & $\partial_\psi$ \\
$\theta=\pi/2$ & $r_0<r<\infty$ & $-\infty<z<-d$ & $\partial_\phi$
\end{tabular}
\end{ruledtabular}
\end{table}

The fact that two different Killing vectors vanish
along distinct portions of the same coordinate
boundary is a consequence of the additional turning
point in the rod diagram. The point
$(r,\theta)=(r_0,\pi/2)$ is precisely the regular
fixed point of the two axial Killing vectors discussed
in Sec.~\ref{sec:axis-regularity}.

An immediate consequence of this observation concerns
the topology of the constant-$t$, constant-$r$
hypersurfaces. For $r_H<r<r_0$, different angular
circles shrink at opposite endpoints of the
$\theta$-interval, giving rise to a three-sphere.
For $r>r_0$, the $\phi$-circle shrinks at both
endpoints, while the $\psi$-circle remains of finite
size at every point of the interval. The corresponding
spatial sections therefore have topology
$S^2\times S^1$. The turning point at $r=r_0$
accounts for the transition between the spherical
topology of the horizon and that of the spatial
sections in the asymptotic BR region.

For convenience, let us introduce the shorthand
notation
\begin{equation}
 q=\frac{r^2}{2},\qquad
 s=\sin^2\theta,\qquad
 c=\cos^2\theta .
 \label{eq:shorthand}
\end{equation}
The three Weyl distances then become
\begin{align}
 R_1&=\sqrt{(d+q-\ell s)^2-4d(q-\ell)s},
 \notag\\
 R_2&=q-\ell s,\qquad
 R_3=q-\ell c .
 \label{eq:weyl-distances-spheroidal}
\end{align}
Introducing the functions
\begin{align}
 U&=\frac{1}{2}\left(R_1+d+z\right),
 \notag\\
 V&=U+qs
   =\frac{1}{2}\left(R_1+d+q+\ell s\right),
 \notag\\
 b&=\frac{d(V-\ell s)}{R_1V},
 \label{eq:metric-functions}
\end{align}
together with
\begin{equation}
 f(r)=1-\frac{2\ell}{r^2},
 \label{eq:blackening-function}
\end{equation}
the magnetised solution
\eqref{eq:BR-black-hole}--\eqref{eq:BR-black-hole-field}
takes the form
\begin{align}
 ds^2={}&-\frac{V}{d}f\,dt^2
 +b\left(\frac{dr^2}{f}+r^2d\theta^2\right)
 \notag\\
 &+r^2\left(
 \frac{Vc}{U}\,d\psi^2
 +\frac{dUs}{V^2}\,d\phi^2
 \right),
 \label{eq:BR-spheroidal}\\
 A={}&\sqrt{\frac{3d}{2}}\,
 \frac{qs}{V}\,d\phi .
 \label{eq:BR-potential-spheroidal}
\end{align}
Here and in what follows, the angular coordinates
retain the identifications determined in
Sec.~\ref{sec:axis-regularity},
\begin{equation}
 \Delta\phi=2\pi,\qquad
 \Delta\psi=\frac{2\pi d}{d+\ell}.
 \label{eq:angular-periods-regular}
\end{equation}

The change in the rod direction at $r=r_0$ can also
be seen directly from the metric. Indeed, along
$\theta=\pi/2$, we have
\begin{equation}
 R_1=|d+\ell-q|,
 \label{eq:R1-axis}
\end{equation}
and hence
\begin{equation}
 U=
 \begin{cases}
 d+\ell-q, & q<d+\ell,\\
 0, & q>d+\ell.
 \end{cases}
 \label{eq:U-axis}
\end{equation}
In the first region, $g_{\psi\psi}$ vanishes while
$g_{\phi\phi}$ remains finite. In the second region,
the apparent indeterminacy in $g_{\psi\psi}$ can be
resolved by means of the identity
\begin{equation}
 \frac{Vc}{U}=\frac{V-d-\ell}{q-\ell},
 \label{eq:angular-identity}
\end{equation}
which yields
\begin{equation}
 g_{\psi\psi}\big|_{\theta=\pi/2}
 =\frac{2q(q-d-\ell)}{q-\ell},
 \qquad q>d+\ell .
\end{equation}
Thus, beyond the turning point, it is the
$\phi$-circle that degenerates, in agreement with
the rod structure described above.

\subsection{Horizon geometry and magnetic flux}
\label{sec:horizon-flux}

Let us first investigate the intrinsic geometry of
the event horizon. At $r=r_H$, the metric functions
simplify considerably,
\begin{align}
 R_1\big|_{r_H}=U\big|_{r_H}
 &=d+\ell\cos^2\theta,\notag\\
 V\big|_{r_H}&=d+\ell,\notag\\
 b\big|_{r_H}&=\frac{d}{d+\ell}.
 \label{eq:horizon-functions}
\end{align}
Defining
\begin{equation}
 \sigma=d+\ell,\qquad
 U_H=d+\ell\cos^2\theta,
\end{equation}
and introducing the $2\pi$-periodic angular coordinate
\begin{equation}
 \widehat{\psi}=\frac{\sigma}{d}\psi ,
\end{equation}
the induced metric on a spatial cross section of the
horizon reads
\begin{align}
 ds_H^2={}&\frac{2d\ell}{\sigma}
 \left[d\theta^2
 +\frac{d\cos^2\theta}{U_H}d\widehat\psi^2
 \right.\notag\\
 &\left.\hspace{22mm}
 +\frac{U_H}{\sigma}\sin^2\theta\,d\phi^2
 \right].
 \label{eq:induced-horizon}
\end{align}
The $\phi$-circle closes smoothly at $\theta=0$,
while the $\widehat\psi$-circle closes smoothly at
$\theta=\pi/2$, confirming that the horizon has
topology $S^3$.

The presence of the external magnetic field manifests
itself in the deformation of the horizon away from
a round three-sphere. This can be appreciated directly
from its intrinsic Ricci scalar,
\begin{equation}
 {}^{(3)}R_H=\frac{\sigma}{d\ell}
 \left[
 3+\frac{d\ell+\ell^2\cos^4\theta}{U_H^2}
 \right],
 \label{eq:horizon-Ricci}
\end{equation}
which depends explicitly on the angular coordinate
$\theta$. The deformation is controlled by the
dimensionless ratio $\ell/d$, measuring the relative
size of the black hole with respect to the curvature
scale of the magnetic background.

Although magnetisation changes the intrinsic geometry
of the horizon, it preserves its area. This property
follows directly from the form of the Harrison
transformation. While the metric components along
the two directions transverse to the magnetising
Killing vector acquire a common factor $\Lambda_B$,
the component along the latter acquires a factor
$\Lambda_B^{-2}$. These contributions cancel in the
determinant of the induced metric.

Indeed, direct integration of
Eq.~\eqref{eq:induced-horizon} gives
\begin{equation}
 \mathcal A_H
 =2\pi^2(2\ell)^{3/2}
 \left(\frac{d}{d+\ell}\right)^2 .
 \label{eq:horizon-area}
\end{equation}
Similarly, the surface gravity associated with the
horizon-generating Killing vector $\xi=\partial_t$
is given by
\begin{align}
 \kappa
 &=\left.\frac{f'(r)}{2}
 \sqrt{\frac{V}{db}}\right|_{r=r_H}
 \notag\\
 &=\frac{d+\ell}{d\sqrt{2\ell}} .
 \label{eq:horizon-kappa}
\end{align}
Both quantities coincide with those of the vacuum
seed for the same normalisation of the timelike
Killing vector and the same angular identifications.
The corresponding Hawking temperature and
Bekenstein--Hawking entropy are therefore
\begin{align}
 T_H&=\frac{d+\ell}{2\pi d\sqrt{2\ell}},
 \notag\\
 S_H&=\frac{\pi^2(2\ell)^{3/2}}{2G_5}
 \left(\frac{d}{d+\ell}\right)^2 .
 \label{eq:temperature-entropy}
\end{align}

Let us now turn to the magnetic flux supporting the
geometry. As discussed above, for $r>r_0$ the
coordinates $(\theta,\phi)$ parametrise a closed
two-sphere at fixed $t$, $r$ and $\psi$. This
provides a natural surface through which the magnetic
flux can be evaluated. From
Eq.~\eqref{eq:BR-potential-spheroidal}, we find
\begin{align}
 A_\phi\big|_{\theta=0}&=0,\notag\\
 A_\phi\big|_{\theta=\pi/2}
 &=\sqrt{\frac{3d}{2}},
 \qquad r>r_0 .
 \label{eq:potential-axes}
\end{align}
Consequently,
\begin{align}
 \Phi_{\rm m}
 &=\int_{S^2}F
 \notag\\
 &=2\pi\left[
 A_\phi\big|_{\theta=\pi/2}
 -A_\phi\big|_{\theta=0}\right]
 \notag\\
 &=2\pi\sqrt{\frac{3d}{2}} .
 \label{eq:magnetic-flux}
\end{align}

The nonvanishing flux implies that the magnetic
potential cannot be globally defined on the
two-sphere. A regular description can be obtained
by introducing two gauge patches,
\begin{align}
 A^{(N)}&=A,\notag\\
 A^{(S)}&=A-\sqrt{\frac{3d}{2}}\,d\phi,
 \label{eq:gauge-patches}
\end{align}
which are regular at the respective poles and
related by a gauge transformation on their overlap.

Notice that the magnetic flux is independent of
both $r$ and the horizon parameter $\ell$.
In particular, it remains nonvanishing when the
black hole is removed. It is therefore a property
of the magnetic background. This interpretation
is also consistent with the spherical topology of
the horizon, which admits no nontrivial two-cycle
on which a magnetic dipole charge could be defined.

\subsection{Asymptotics and the Bertotti--Robinson limit}
\label{sec:BR-asymptotics}

We now examine the asymptotic behaviour of the
solution. At large radial distances, keeping $d$
and $\ell$ fixed, the functions entering
Eq.~\eqref{eq:BR-spheroidal} behave as
\begin{align}
 R_1&=\frac{r^2}{2}+d\cos(2\theta)
 -\ell\sin^2\theta+O(r^{-2}),
 \notag\\
 U&=\left(\frac{r^2}{2}+d\right)\cos^2\theta
 +O(r^{-2}),
 \notag\\
 V&=\frac{r^2}{2}+d\cos^2\theta+O(r^{-2}),
 \notag\\
 b&=\frac{2d}{r^2}+O(r^{-4}).
 \label{eq:asymptotic-functions}
\end{align}
The leading asymptotic form of the metric is thus
\begin{align}
 ds^2\sim{}&
 -\frac{r^2}{2d}dt^2
 +\frac{2d}{r^2}dr^2+r^2d\psi^2
 \notag\\
 &+2d\,d\theta^2
 +\frac{d}{2}\sin^2(2\theta)d\phi^2,
 \label{eq:asymptotic-metric-theta}
\end{align}
while the magnetic potential approaches
\begin{equation}
 A=\sqrt{\frac{3d}{2}}\sin^2\theta\,d\phi
 +O(r^{-2}).
 \label{eq:asymptotic-potential}
\end{equation}

The geometrical interpretation of the angular
coordinate $\theta$ in the asymptotic region becomes
particularly transparent upon introducing
\begin{equation}
 \Theta=2\theta,\qquad 0\leq\Theta\leq\pi .
\end{equation}
In terms of this angle, the asymptotic solution
takes the familiar form
\begin{align}
 ds^2\sim{}&
 -\frac{r^2}{2d}dt^2
 +\frac{2d}{r^2}dr^2+r^2d\psi^2
 \notag\\
 &+\frac{d}{2}
 \left(d\Theta^2+\sin^2\Theta\,d\phi^2\right),
 \label{eq:asymptotic-BR}\\
 F\sim{}&
 \sqrt{\frac{3d}{8}}\sin\Theta\,
 d\Theta\wedge d\phi .
 \label{eq:asymptotic-BR-field}
\end{align}
We thus recognise the direct product geometry
$\mathrm{AdS}_3\times S^2$, with curvature radii
\begin{equation}
 L_{\mathrm{AdS}_3}=\sqrt{2d},
 \qquad R_{S^2}=\sqrt{\frac{d}{2}},
 \label{eq:BR-radii}
\end{equation}
satisfying $L_{\mathrm{AdS}_3}=2R_{S^2}$.

It is worth emphasising the different geometrical
roles played by $\theta$ in the two regions.
Near the horizon, it parametrises the interval
between the two independent rotational axes of
a three-sphere. In the asymptotic region, $2\theta$
becomes the usual polar angle of the magnetic
two-sphere, while $\psi$ parametrises the spatial
circle of the $\mathrm{AdS}_3$ factor. This change
in the geometrical interpretation of the angular
coordinates is precisely what is encoded in the
rod structure of Table~\ref{tab:rod-spheroidal}.

The asymptotic behaviour can be further characterised
by evaluating the curvature and electromagnetic
invariants, which yield
\begin{align}
 R&\longrightarrow\frac{1}{d},\notag\\
 R_{AB}R^{AB}&\longrightarrow\frac{11}{d^2},
 \notag\\
 R_{ABCD}R^{ABCD}&\longrightarrow\frac{19}{d^2},
 \notag\\
 F_{AB}F^{AB}&\longrightarrow\frac{3}{d}.
 \label{eq:asymptotic-invariants}
\end{align}
These coincide with the corresponding invariants
of the five-dimensional magnetic BR universe.

For finite $\ell$, the angular identification
$\Delta\psi=2\pi d/(d+\ell)$ retains a dependence
on the horizon parameter. The resulting spacetime
is therefore asymptotically locally BR, with the
same curvature radii and magnetic flux as the
homogeneous background.

The latter can be recovered everywhere by removing
the horizon rod, which amounts to taking $\ell\to0$
at fixed $d$. In this limit, $f=1$ and
\begin{align}
 R_1&=\sqrt{d^2+q^2+2dq\cos(2\theta)},
 \notag\\
 V&=\frac{1}{2}(R_1+d+q),\qquad
 b=\frac{d}{R_1}.
 \label{eq:background-functions}
\end{align}
To exhibit the global BR geometry explicitly,
we introduce the standard radial and angular
coordinates of its two factors through
\begin{align}
 \cosh^2\eta&=\frac{V}{d},\notag\\
 \sin^2\frac{\Theta}{2}
 &=\frac{q\sin^2\theta}{V},
 \label{eq:global-BR-transformation}
\end{align}
together with the rescaling $t=\sqrt{2d}\,\tau$.
The line element and electromagnetic field then
reduce exactly to
\begin{align}
 ds_{\rm BR}^2={}&2d\left(
 -\cosh^2\eta\,d\tau^2+d\eta^2
 \right.\notag\\
 &\left.\hspace{13mm}
 +\sinh^2\eta\,d\psi^2\right)
 \notag\\
 &+\frac{d}{2}
 \left(d\Theta^2+\sin^2\Theta\,d\phi^2\right),
 \label{eq:BR-global}\\
 F_{\rm BR}={}&\sqrt{\frac{3d}{8}}
 \sin\Theta\,d\Theta\wedge d\phi ,
 \label{eq:BR-global-field}
\end{align}
where $0\leq\eta<\infty$, $0\leq\Theta\leq\pi$,
and both angular coordinates $\phi$ and $\psi$
have period $2\pi$.

In particular, the finite $\psi$-rod of the
black-hole solution becomes, in the absence of
the horizon, the complete magnetic two-sphere
located at the origin of global $\mathrm{AdS}_3$.
This observation provides a geometrical
interpretation of the horizon insertion performed
in Sec.~\ref{sec:seed}.

\subsection{Global extension and the antipodal region}
\label{sec:extension}

An important question concerns the global structure
of the solution and, in particular, the possible
existence of an additional curvature singularity
at the pole opposite the black hole. This issue
is especially relevant in view of the
four-dimensional Alekseev--Garc\'ia solution and
the static limit of the Kerr--BR family, whose
global extensions reveal the presence of an
antipodal naked singularity
\cite{OrtaggioAstorino2018,ZhouEtAl2026}.
In the four-dimensional Schwarzschild--BR coordinates,
continuation through $r=\infty$ away from the axis
leads to a negative-$r$ region~\cite{Ovcharenko:2026ooh}
in which $r=0$ corresponds to the antipodal singularity
of the balanced Alekseev--Garc\'ia solution
\cite[Appendix~A]{ZhouEtAl2026}.

The coordinate system introduced above allows us
to address this question directly. As follows
from Table~\ref{tab:rod-spheroidal}, both poles
of the asymptotic magnetic two-sphere are already
contained within the domain covered by
Eq.~\eqref{eq:BR-spheroidal}. The pole opposite
the black hole corresponds to the semi-infinite
$\phi$-axis located at $\theta=\pi/2$ and
$r>r_0$. Along this axis,
\begin{equation}
 R_1=q-d-\ell,\qquad U=0,\qquad V=q,
\end{equation}
and the norm of the timelike Killing vector
reduces to
\begin{equation}
 -g_{tt}\big|_{\theta=\pi/2}
 =\frac{q-\ell}{d}\geq1 .
 \label{eq:antipodal-lapse}
\end{equation}
The axis extends from the regular turning point
$r=r_0$ to infinity, without encountering an
additional Killing horizon or curvature singularity.

It remains to establish whether the asymptotic
region itself admits a further extension of the
kind encountered in four dimensions. For this
purpose, consider a causal geodesic with conserved
energy
\begin{equation}
 E=-g_{tt}\dot t ,
\end{equation}
where the overdot denotes differentiation with
respect to an affine parameter $\lambda$. The
normalisation of the tangent vector gives
\begin{align}
 -\varepsilon={}&-\frac{dE^2}{Vf}
 +\frac{b}{f}\dot r^2
 +br^2\dot\theta^2
 \notag\\
 &+g_{\psi\psi}\dot\psi^2
 +g_{\phi\phi}\dot\phi^2 ,
 \label{eq:geodesic-normalisation}
\end{align}
with $\varepsilon=1$ for timelike geodesics and
$\varepsilon=0$ for null geodesics. Since the
spatial metric is positive definite in the
exterior, we obtain the bound
\begin{equation}
 b\dot r^2+\varepsilon f
 \leq\frac{dE^2}{V}.
 \label{eq:geodesic-bound}
\end{equation}

For timelike geodesics, the right-hand side
vanishes asymptotically while $f\to1$, implying
that $r$ remains bounded. For null geodesics,
on the other hand,
\begin{equation}
 \dot r^2\leq\frac{dE^2}{bV}
 =E^2+O(r^{-2}).
 \label{eq:null-geodesic-bound}
\end{equation}
Consequently, any null geodesic escaping towards
$r=\infty$ requires an infinite affine parameter
to reach the asymptotic boundary. This conclusion
also holds for geodesics approaching either pole
of the magnetic two-sphere.

The asymptotic region therefore lies at infinite
affine distance. In particular, there is no
additional exterior region accessible through
a continuation across a coordinate infinity
at finite affine parameter.

Let us now examine the extension across the
black-hole horizon. The metric functions $U$,
$V$ and $b$ are finite and strictly positive at
$r=r_H$, where
\begin{equation}
 \frac{V}{d}\bigg|_{r_H}
 =\frac{\sigma}{d},\qquad
 b\big|_{r_H}=\frac{d}{\sigma}.
\end{equation}
The apparent singularity in the radial component
of the metric can be removed by introducing an
ingoing coordinate
\begin{equation}
 v=t+\frac{1}{2\kappa}
 \ln\left|\frac{r-r_H}{r_H}\right|.
 \label{eq:ingoing-coordinate}
\end{equation}
Indeed, in the resulting coordinate system,
\begin{align}
 g_{vr}&=\frac{Vf}{2d\kappa(r-r_H)},
 \notag\\
 g_{rr}&=\frac{b}{f}
 -\frac{Vf}{4d\kappa^2(r-r_H)^2}.
 \label{eq:ingoing-components}
\end{align}
Using Eq.~\eqref{eq:horizon-kappa}, one readily
verifies that the divergent contributions to
$g_{rr}$ cancel, while $g_{vr}\to1$ at the
horizon. The metric and the electromagnetic
field thus extend smoothly into the region
$0<r<r_H$. An analogous outgoing coordinate
provides the extension across the past horizon.

Throughout the interior, the expression
\begin{equation}
 R_1^2=(d+q-\ell s)^2+4d(\ell-q)s
\end{equation}
is strictly positive. Moreover, the identity
\begin{equation}
 2(V-\ell s)=R_1+d+q-\ell s>0
\end{equation}
implies that $V>0$ and $b>0$. Since
$q<\ell$ throughout the interior, we also have
\begin{equation}
 U=(V-\ell s)+(\ell-q)s>0.
\end{equation}
Consequently,
\begin{equation}
 g^{rr}=\frac{f}{b}<0,\qquad 0<r<r_H,
\end{equation}
so that $r$ becomes a timelike coordinate in the
black-hole interior. No additional Killing horizon
is encountered before reaching $r=0$.

To characterise the nature of this surface, we
consider the small-$r$ behaviour of the metric
functions,
\begin{align}
 U&=d+\ell\sin^2\theta+O(r^2),
 \notag\\
 V&=d+\ell\sin^2\theta+O(r^2),
 \notag\\
 b&=\frac{d^2}{(d+\ell\sin^2\theta)^2}
 +O(r^2).
 \label{eq:interior-functions}
\end{align}
The remaining proper time along curves of fixed
$t$, $\theta$, $\phi$ and $\psi$ is therefore
asymptotically given by
\begin{equation}
 \tau_{\rm s}\sim
 \frac{d\,r^2}
 {2\sqrt{2\ell}(d+\ell\sin^2\theta)} .
 \label{eq:singularity-proper-time}
\end{equation}
The scale factor along the now spacelike $t$
direction grows as $\tau_{\rm s}^{-1/2}$, whereas
the three angular scale factors decay as
$\tau_{\rm s}^{1/2}$. The geometry thus exhibits
the characteristic Kasner behaviour of the
five-dimensional Schwarzschild--Tangherlini
singularity.

In particular, the leading divergence of the
Kretschmann scalar is
\begin{equation}
 R_{ABCD}R^{ABCD}\sim
 \frac{288\ell^2}{r^8}
 \left(1+\frac{\ell}{d}\sin^2\theta\right)^4 .
 \label{eq:interior-curvature}
\end{equation}
The surface $r=0$ is therefore a spacelike
curvature singularity hidden behind the event
horizon.

We conclude that the five-dimensional solution
is free from the antipodal naked singularity
encountered in its static four-dimensional counterpart.
The additional axial Killing direction allows
the magnetic two-sphere to close smoothly at
the pole opposite the black hole through the
regular turning point of the rod structure.
The only curvature singularity of the resulting
spacetime lies in the black-hole and white-hole
interiors of its analytic extension.

\subsection{The Schwarzschild--Tangherlini limit}
\label{sec:Tangherlini}

Finally, let us investigate the limit in which
the external magnetic field is switched off.
An important aspect of the present construction
is that the magnetic field strength and the
curvature scale of the vacuum seed are related
through the regularity condition
\eqref{eq:regular-B}. Consequently, setting
$B=0$ at fixed $d$ would simply recover the
original singular vacuum seed. To switch off
the magnetic field while preserving regularity,
one must instead take
\begin{equation}
 d\longrightarrow\infty,
 \qquad \ell=\mathrm{const}.
 \label{eq:flat-limit}
\end{equation}
In this limit, both curvature radii of the
magnetic BR background diverge, while the
turning point $r_0=\sqrt{2(d+\ell)}$ is pushed
to infinity.

The latter observation has a simple interpretation
in terms of the rod structure. As $d\to\infty$,
the finite $\psi$-rod becomes semi-infinite,
whereas the additional $\phi$-rod disappears
from every finite region of the spacetime.
The horizon is then bounded by two semi-infinite
spacelike rods with different directions,
precisely as in the Schwarzschild--Tangherlini
geometry.

Indeed, keeping $r$, $\theta$ and $\ell$ fixed,
the metric functions satisfy
\begin{align}
 \frac{R_1}{d}&\longrightarrow1,\qquad
 \frac{U}{d}\longrightarrow1,\notag\\
 \frac{V}{d}&\longrightarrow1,\qquad
 b\longrightarrow1,
\end{align}
while the electromagnetic potential behaves as
\begin{equation}
 A=\sqrt{\frac{3}{2d}}\,
 \frac{r^2}{2}\sin^2\theta\,d\phi
 +O(d^{-3/2}).
\end{equation}
Since $\Delta\psi\to2\pi$, the resulting line
element reduces to the five-dimensional
Schwarzschild--Tangherlini solution
\cite{Tangherlini1963},
\begin{align}
 ds^2={}&-f(r)dt^2+\frac{dr^2}{f(r)}
 +r^2\left(d\theta^2
 +\sin^2\theta\,d\phi^2\right.
 \notag\\
 &\left.\hspace{35mm}
 +\cos^2\theta\,d\psi^2\right),
 \label{eq:Tangherlini-metric}
\end{align}
with
\begin{equation}
 f(r)=1-\frac{2\ell}{r^2}.
\end{equation}
The horizon radius and ADM mass of this
asymptotically flat solution are
\begin{equation}
 r_H=\sqrt{2\ell},\qquad
 M_{\rm ADM}=\frac{3\pi\ell}{4G_5}.
 \label{eq:Tangherlini-mass}
\end{equation}
In the same limit, Eqs.~\eqref{eq:horizon-area}
and~\eqref{eq:horizon-kappa} yield
\begin{equation}
 \mathcal A_H=2\pi^2r_H^3,\qquad
 \kappa=\frac{1}{r_H},
\end{equation}
while the intrinsic Ricci scalar
\eqref{eq:horizon-Ricci} reduces to
\begin{equation}
 {}^{(3)}R_H=\frac{6}{r_H^2},
\end{equation}
as expected for a round three-sphere of radius
$r_H$.

\section{Discussion and conclusions}
\label{sec:conclusions}

In this work, we have constructed an exact solution
of the five-dimensional Einstein--Maxwell equations
describing a static black hole immersed in a magnetic
Bertotti--Robinson universe. The resulting spacetime
possesses a regular event horizon of spherical topology,
is free from conical defects and exhibits asymptotically
locally $\mathrm{AdS}_3\times S^2$ geometry. It approaches
the homogeneous magnetic BR universe in the absence
of the black hole and continuously recovers the
Schwarzschild--Tangherlini solution when the external
magnetic field is switched off.

A central ingredient of our construction is the
identification of a suitable vacuum seed upon which
the magnetic Harrison transformation acts. While
the magnetisation of Minkowski spacetime naturally
leads to the Melvin universe, obtaining a homogeneous
magnetic BR background requires a substantially
different starting geometry. We have shown that a
particular singular Ricci-flat spacetime provides
precisely such a seed. Its defining feature is that
the Harrison factor can compensate exactly for the
warping of the anti-de Sitter sections, rendering
their curvature radius constant while simultaneously
completing the transverse geometry into a smooth
two-sphere. In this way, the homogeneous magnetic
BR universe emerges through the magnetisation of
a singular vacuum geometry.

The introduction of a black hole into this background
can then be addressed entirely within the vacuum
sector by exploiting the generalised Weyl formalism.
Remarkably, the insertion of a finite horizon rod
preserves the mechanism responsible for the
regularisation of the seed. The magnetic field
strength required to eliminate the naked curvature
singularity and ensure the simultaneous regularity
of the symmetry axes coincides precisely with that
required to generate the homogeneous BR universe
in the absence of the black hole. This condition
is independent of the horizon parameter, allowing
the size of the black hole and the curvature scale
of the magnetic background to be specified
independently.

It is instructive to briefly examine how the
construction developed here operates in four
dimensions. In this case, both the
Alekseev--Garc\'ia solution and the static limit
of the Kerr--BR family are already known, allowing
us to test the procedure against existing exact
solutions.

Specialising the vacuum background of
Sec.~\ref{sec:background} to four dimensions
and introducing $x=\sinh\eta$, $y=2u/L-1$
and $t=L\tau$, the corresponding gravitational
Weyl potential, defined through
$g_{tt}=-e^{2\mathcal U_0}$, reads
\begin{equation}
 \mathcal U_0=
 \frac{1}{2}\ln(1+x^2)
 +\ln\left(\frac{1+y}{2}\right),
 \label{eq:discussion-background}
\end{equation}
where $x\in\mathbb{R}$, $-1<y\leq1$, and the
canonical Weyl coordinates are given by
\begin{equation}
 \varrho=L\sqrt{(1+x^2)(1-y^2)},
 \qquad Z=Lxy .
 \label{eq:discussion-Weyl}
\end{equation}
A Schwarzschild black hole can then be introduced
by superposing a finite rod of length $2m$,
centred at $Z=0$,
\begin{equation}
 \mathcal U=\mathcal U_0+
 \frac{1}{2}\ln\left(
 \frac{R_++R_--2m}{R_++R_-+2m}
 \right),
 \label{eq:discussion-superposition}
\end{equation}
with $R_\pm=\sqrt{\varrho^2+(Z\mp m)^2}$.
The remaining metric function follows from the
standard Weyl quadratures.

Defining $P=(R_++R_-)/(2L)$ and $\mu=m/L$,
the squared norm of the axial Killing vector
of the resulting vacuum geometry is
\begin{equation}
 X^2=\varrho^2e^{-2\mathcal U}
 =4L^2\frac{1-y}{1+y}
 \frac{P+\mu}{P-\mu}.
 \label{eq:discussion-axial}
\end{equation}
The magnetic Harrison transformation with
$B=-1/L$, precisely the value required to
generate the homogeneous BR universe in the
absence of the horizon rod, yields
\begin{equation}
 \Lambda=1+\frac{B^2}{4}X^2
 =\frac{2(P-\mu y)}{(1+y)(P-\mu)}.
 \label{eq:discussion-Harrison}
\end{equation}
The resulting Einstein--Maxwell solution takes
the form
\begin{align}
 ds^2={}&-e^{2\Psi}(1+x^2)dt^2
 \notag\\
 &+L^2e^{2\Gamma}
 \left(\frac{dx^2}{1+x^2}
 +\frac{dy^2}{1-y^2}\right)
 \notag\\
 &+L^2e^{-2\Psi}(1-y^2)d\phi^2,
 \label{eq:discussion-4D-metric}\\
 A={}&-L(1-y)\frac{P+\mu}{P-\mu y}\,d\phi,
 \label{eq:discussion-4D-potential}
\end{align}
where
\begin{align}
 e^{2\Psi}&=\frac{(P-\mu y)^2}{P^2-\mu^2},
 \notag\\
 e^{2\Gamma}&=\frac{L^2(P+\mu y)^2}{R_+R_-}.
 \label{eq:discussion-4D-functions}
\end{align}
Upon identifying
\begin{equation}
 x=\sinh\frac{z}{L},\qquad
 y=\cos\frac{\rho}{L},
\end{equation}
we recover precisely the balanced
Alekseev--Garc\'ia solution
\cite{AlekseevGarcia1996,OrtaggioAstorino2018},
which has recently been shown to be globally
equivalent to the appropriately extended static
limit of the Kerr--BR geometry
\cite{KerrBR2025,ZhouEtAl2026}.

The intermediate vacuum geometry obtained in
this way coincides locally with that derived
in Ref.~\cite{Barrientos:2026} through the
demagnetisation of the Alekseev--Garc\'ia
solution. It is worth recalling that the global
interpretation of this intermediate geometry
requires some care. As pointed out in
Ref.~\cite{Herdeiro:2026jem}, the corresponding
demagnetised solutions admit a Weyl
representation in which a distributional
matter source becomes apparent. The local
vacuum character of the intermediate
geometry should therefore be distinguished
from its global completion.
A related procedure involving the
demagnetisation of the Kerr--BR family and the
subsequent remagnetisation of its static vacuum
limit was developed in Ref.~\cite{MaLu:2026}.
Related decompositions of auxiliary harmonic
potentials into background and rod contributions
have also been employed in the construction of
dilatonic BR black holes
\cite{Hong:2026hsa}.

The interest of the present formulation lies in
the possibility of constructing the requisite
vacuum geometry directly from a prescribed
background and a suitable distribution of Weyl
rods. In particular, no knowledge of the final
electrovacuum black-hole solution is required
at any stage of the construction. This feature
becomes especially valuable in higher dimensions,
where the corresponding black-hole geometries
are largely unexplored.

Perhaps the most striking difference between the
four- and five-dimensional constructions concerns
their global structure. In four dimensions, the
balanced Alekseev--Garc\'ia solution, equivalently
described by the static Kerr--BR geometry upon
its appropriate global extension, necessarily
possesses a naked curvature singularity at the
antipodal locus of the magnetic two-sphere
\cite{OrtaggioAstorino2018,ZhouEtAl2026}.
Consequently, despite the regularity of the
black-hole horizon and the absence of conical
defects, the domain of outer communication
remains singular.

The extended rotating Kerr--BR geometry also contains
a naked ring singularity~\cite{Zhou:2026tkm,Zhou:2026fvj}.
In the extension described in Ref.~\cite{ZhouEtAl2026},
two black holes share a common exterior. In the regular
static limit, the area of the second horizon vanishes
and this horizon degenerates into the antipodal
curvature singularity.

The four-dimensional construction presented above
provides a direct interpretation of the static
antipodal singularity. The transformation to canonical
Weyl coordinates~\eqref{eq:discussion-Weyl} is
invariant under the simultaneous reflection
$(x,y)\to(-x,-y)$. Consequently, the finite
Schwarzschild rod $\varrho=0$, $|Z|<m$, is
associated with two distinct intervals in the
original coordinates,
\begin{equation}
 y=\pm1,\qquad |x|<\mu .
 \label{eq:discussion-antipodal}
\end{equation}
Along both intervals $P=\mu$, although their
geometrical character after magnetisation is
entirely different. At $y=1$, the simultaneous
vanishing of the numerator and denominator of
$e^{2\Psi}$ gives rise to a regular Killing
horizon. At $y=-1$, the numerator remains finite
while the denominator vanishes, leading to the
antipodal curvature singularity. In particular,
for fixed $|x|<\mu$, the norm of the timelike
Killing vector behaves as
\begin{equation}
 -g_{tt}=
 \frac{2(\mu^2-x^2)}{1+y}+O(1),
 \qquad y\to-1 .
\end{equation}
The electromagnetic invariant similarly diverges
according to
\begin{align}
 F_{\alpha\beta}F^{\alpha\beta}
 ={}&\frac{4(1+x^2)(\mu^2-x^2)^2}
 {L^2\mu^2(1+\mu^2)^2}
 \notag\\
 &\times\frac{1}{1+y}+O(1).
 \label{eq:discussion-antipodal-invariant}
\end{align}
Thus, the same finite rod introduced in the
auxiliary Weyl space is associated with a regular
event horizon and a naked curvature singularity
at opposite poles of the magnetic two-sphere.

The five-dimensional construction naturally
resolves this problem. The additional rotational
Killing direction allows for a different rod
structure, in which a finite spacelike rod
separates the horizon from the semi-infinite
$\phi$-axis associated with the opposite pole
of the magnetic two-sphere. Both axial Killing
vectors vanish at their common regular fixed
point, allowing the geometry to close smoothly
in the antipodal region. The same feature accounts
for the transition between the $S^3$ topology
of spatial sections near the horizon and the
$S^2\times S^1$ topology of those in the
asymptotic region. Both poles of the magnetic
two-sphere are therefore smoothly incorporated
into the exterior geometry, and the analytic
extension across the event horizon reveals only
a spacelike curvature singularity hidden behind
it. The resulting spacetime thus describes a
static black hole immersed in a magnetic BR
universe with a completely regular domain of
outer communication.

Several directions for further investigation
follow naturally from these results. An immediate
extension concerns the inclusion of angular
momentum. In five dimensions, the existence of
two independent planes of rotation, together
with the preferred axial direction selected by
the magnetic Harrison transformation, gives
rise to inequivalent possibilities for
constructing rotating black holes in BR
backgrounds. The analysis of these rotating
generalisations will be presented elsewhere.
It would also be interesting to investigate
whether the construction developed here can
be extended to higher spacetime dimensions and
to black objects with nonspherical horizon
topology, as well as to establish a consistent
thermodynamic description of black holes in
magnetic BR backgrounds.

\acknowledgments
A.C. is grateful to Professors Kenneth Hong and Edward Teo
for the stimulating discussions during his visit to their
research group at the National University of Singapore.
A.C. is partially supported by FONDECYT grant No.~1250318.

\bibliography{biblio}

@article{Melvin1964,
  author = {Melvin, M. A.},
  title = {Pure magnetic and electric geons},
  journal = {Phys. Lett.},
  volume = {8},
  pages = {65--68},
  year = {1964},
  doi = {10.1016/0031-9163(64)90801-7}
}

@article{Bertotti1959,
  author = {Bertotti, B.},
  title = {Uniform Electromagnetic Field in the Theory of General Relativity},
  journal = {Phys. Rev.},
  volume = {116},
  pages = {1331},
  year = {1959},
  doi = {10.1103/PhysRev.116.1331}
}

@article{Robinson1959,
  author = {Robinson, I.},
  title = {A Solution of the {Maxwell--Einstein} Equations},
  journal = {Bull. Acad. Polon. Sci. Ser. Sci. Math. Astron. Phys.},
  volume = {7},
  pages = {351--352},
  year = {1959}
}

@article{Sorokin:2011rr,
  author = {Sorokin, D. and Tseytlin, A. and Wulff, L. and Zarembo, K.},
  title = {Superstrings in {$AdS_2 \times S^2 \times T^6$}},
  journal = {J. Phys. A},
  volume = {44},
  pages = {275401},
  year = {2011},
  doi = {10.1088/1751-8113/44/27/275401},
  eprint = {1104.1793},
  archivePrefix = {arXiv},
  primaryClass = {hep-th}
}

@article{Ernst1976,
  author = {Ernst, Frederick J.},
  title = {Black holes in a magnetic universe},
  journal = {J. Math. Phys.},
  volume = {17},
  pages = {54--56},
  year = {1976},
  doi = {10.1063/1.522781}
}

@article{AlekseevGarcia1996,
  author = {Alekseev, George A. and Garcia, Alberto A.},
  title = {{Schwarzschild} black hole immersed in a homogeneous electromagnetic field},
  journal = {Phys. Rev. D},
  volume = {53},
  pages = {1853--1867},
  year = {1996},
  doi = {10.1103/PhysRevD.53.1853}
}

@article{OrtaggioAstorino2018,
  author = {Ortaggio, Marcello and Astorino, Marco},
  title = {Ultrarelativistic boost of a black hole in the magnetic universe of {Levi-Civita--Bertotti--Robinson}},
  journal = {Phys. Rev. D},
  volume = {97},
  pages = {104052},
  year = {2018},
  doi = {10.1103/PhysRevD.97.104052},
  eprint = {1805.05382},
  archivePrefix = {arXiv},
  primaryClass = {gr-qc}
}

@article{KerrBR2025,
  author = {Podolsk{\'y}, Ji{\v r}{\'i} and Ovcharenko, Hryhorii},
  title = {{Kerr} Black Hole in a Uniform {Bertotti--Robinson} Magnetic Field: An Exact Solution},
  journal = {Phys. Rev. Lett.},
  volume = {135},
  pages = {181401},
  year = {2025},
  doi = {10.1103/rfgv-ybz5},
  eprint = {2507.05199},
  archivePrefix = {arXiv},
  primaryClass = {gr-qc}
}

@misc{Hong:2026hsa,
    author = "Hong, Kenneth",
    title = {{Dilatonic Reissner--Nordstr{\"o}m black holes in a Bertotti--Robinson magnetic background}},
    eprint = "2609.31408",
    archivePrefix = "arXiv",
    primaryClass = "gr-qc",
    month = "9",
    year = "2026"
}

@article{Cardoso:2004uz,
  author = {Cardoso, Vitor and Dias, Oscar J. C. and
            Lemos, Jos{\'e} P. S.},
  title = {{Nariai}, {Bertotti--Robinson} and
           {anti-Nariai} solutions in higher dimensions},
  journal = {Phys. Rev. D},
  volume = {70},
  pages = {024002},
  year = {2004},
  doi = {10.1103/PhysRevD.70.024002},
  eprint = {hep-th/0401192},
  archivePrefix = {arXiv}
}

@article{Bouchareb:2014,
  author = {Bouchareb, Adel and Chen, Chiang-Mei and
            Cl{\'e}ment, G{\'e}rard and Gal'tsov, Dmitri},
  title = {{Bertotti--Robinson} and soliton string
           solutions of {$D=5$} minimal supergravity},
  journal = {Phys. Rev. D},
  volume = {90},
  pages = {024047},
  year = {2014},
  doi = {10.1103/PhysRevD.90.024047},
  eprint = {1405.0269},
  archivePrefix = {arXiv},
  primaryClass = {hep-th}
}

@article{Dorn:2003,
  author = {Dorn, Harald and Salizzoni, Mario and
            Sieg, Christoph},
  title = {On the propagator of a scalar field in
           {$\mathrm{AdS}\times S$} and in its
           plane wave limit},
  journal = {JHEP},
  volume = {2005},
  number = {02},
  pages = {047},
  year = {2005},
  doi = {10.1088/1126-6708/2005/02/047},
  eprint = {hep-th/0307229},
  archivePrefix = {arXiv}
}

@article{Ortaggio:2004,
  author = {Ortaggio, Marcello},
  title = {Higher dimensional black holes in
           external magnetic fields},
  journal = {JHEP},
  volume = {2005},
  number = {05},
  pages = {048},
  year = {2005},
  doi = {10.1088/1126-6708/2005/05/048},
  eprint = {gr-qc/0410048},
  archivePrefix = {arXiv}
}

@article{Emparan:2001wk,
  author = {Emparan, Roberto and Reall, Harvey S.},
  title = {Generalized {Weyl} solutions},
  journal = {Phys. Rev. D},
  volume = {65},
  pages = {084025},
  year = {2002},
  doi = {10.1103/PhysRevD.65.084025},
  eprint = {hep-th/0110258},
  archivePrefix = {arXiv}
}

@article{Barrientos:2026,
  author = {Barrientos, Jos{\'e} and Cisterna, Adolfo and
            D{\'i}az, Amaro and M{\"u}ller, Keanu},
  title = {From {Bertotti--Robinson} to vacuum:
           New exact solutions in general relativity
           via {Harrison} and inversion symmetries},
  journal = {Phys. Lett. B},
  volume = {882},
  pages = {141017},
  year = {2026},
  doi = {10.1016/j.physletb.2026.141017},
  eprint = {2602.17581},
  archivePrefix = {arXiv},
  primaryClass = {gr-qc}
}

@misc{MaLu:2026,
  author = {Ma, Liang and L{\"u}, H.},
  title = {Demagnetizing {KBR} and New
           {Ricci}-flat Rotating Metric},
  year = {2026},
  eprint = {2605.13954},
  archivePrefix = {arXiv},
  primaryClass = {gr-qc}
}

@misc{Astorino:2026,
  author = {Astorino, Marco},
  title = {{Reissner--Nordstr\"om} in the
           {Bertotti--Robinson--Bonnor--Melvin}
           electromagnetic field},
  year = {2026},
  eprint = {2609.00882},
  archivePrefix = {arXiv},
  primaryClass = {gr-qc}
}

@misc{ZhouEtAl2026,
  author = {Zhou, Yu-Sen and Fu, Wen-Tao and
            Cao, Li-Ming and Cai, Rong-Gen},
  title = {On the Extended
           {Kerr--Newman--Bertotti--Robinson}
           Spacetime: Two Black Holes and a Naked
           Singularity in {Bertotti--Robinson} Universe},
  year = {2026},
  eprint = {2609.20626},
  archivePrefix = {arXiv},
  primaryClass = {gr-qc}
}

@misc{Hong:2026,
    author = "Hong, Kenneth",
    title = "{The subcritical accelerating Schwarzschild-Bertotti-Robinson family}",
    eprint = "2610.31035",
    archivePrefix = "arXiv",
    primaryClass = "gr-qc",
    month = "10",
    year = "2026"
}

@misc{Furugori:2026pdt,
    author = "Furugori, Hideo and Sakamoto, Jun-ichi and Tomizawa, Shinya",
    title = "{Multi--black holes in Bertotti--Robinson spacetime}",
    eprint = "2606.28232",
    archivePrefix = "arXiv",
    primaryClass = "hep-th",
    reportNumber = "TTI-MATHPHYS-42, OU-HET-1316",
    month = "6",
    year = "2026"
}

@misc{Ma:2026gdn,
  author = {Ma, Liang and L{\"u}, H.},
  title = {{Ricci}-flat Seeds, Trombone Rescaling and
           Magnetizing {Kerr} Black Holes},
  year = {2026},
  eprint = {2610.30256},
  archivePrefix = {arXiv},
  primaryClass = {gr-qc}
}

@article{Herdeiro:2026jem,
  author = {Herdeiro, Carlos A. R. and Novo, Jo{\~a}o P. A.},
  title = {Vacuum, ma non troppo: hidden matter distribution
           in symmetry-transformed electrovacuum spacetimes},
  journal = {Class. Quantum Grav.},
  volume = {43},
  number = {16},
  pages = {165015},
  year = {2026},
  doi = {10.1088/1361-6382/ae970b},
  eprint = {2605.18967},
  archivePrefix = {arXiv},
  primaryClass = {gr-qc}
}

@misc{Furugori:2026qbb,
  author = {Furugori, Hideo and Tomizawa, Shinya},
  title = {Generalized Black Holes with Fully
           Non-aligned Electromagnetic Fields},
  year = {2026},
  eprint = {2609.10332},
  archivePrefix = {arXiv},
  primaryClass = {gr-qc}
}

@misc{Ma:2026rro,
  author = {Ma, Liang and Wu, Peng-Yu and L{\"u}, H.},
  title = {{Schwarzschild} Black Hole in Uniform
           Magnetic Field in
           {Einstein--Maxwell--Dilaton} Theories},
  year = {2026},
  eprint = {2609.19261},
  archivePrefix = {arXiv},
  primaryClass = {hep-th}
}

@misc{Ma:2026ima,
    author = "Ma, Liang and Lu, H.",
    title = "{New Rotating Black Hole in Electromagnetic Fields: Cosmological Horizon without Cosmological Constant}",
    eprint = "2606.23782",
    archivePrefix = "arXiv",
    primaryClass = "gr-qc",
    month = "6",
    year = "2026"
}

@article{Hu:2026slp,
    author = "Hu, Li and Cai, Rong-Gen and Wang, Shao-Jiang",
    title = "{Thermodynamics of Kerr-Bertotti-Robinson black hole}",
    eprint = "2603.18821",
    archivePrefix = "arXiv",
    primaryClass = "gr-qc",
    doi = "10.1103/dybn-n2vx",
    journal = "Phys. Rev. D",
    volume = "114",
    number = "4",
    pages = "L041501",
    year = "2026"
}

@article{Zhang:2026myb,
    author = "Zhang, Zeng-Yi and Li, Xiang-Qian and Yan, Hao-Peng and Yue, Xiao-Jun",
    title = "{Optical appearance of the Kerr-Bertotti-Robinson black hole with a magnetically driven synchrotron emissivity model}",
    eprint = "2605.09593",
    archivePrefix = "arXiv",
    primaryClass = "astro-ph.HE",
    doi = "10.1140/epjc/s10052-026-16174-1",
    journal = "Eur. Phys. J. C",
    volume = "86",
    number = "8",
    pages = "945",
    year = "2026"
}

@article{Hassanabadi:2026fzz,
    author = "Hassanabadi, Hassan and Good, Michael R. R. and Zare, Soroush and Luongo, Orlando and Kafikang, Fariba",
    title = "{Optical and thermodynamic properties of Kerr-Bertotti-Robinson black holes}",
    eprint = "2607.11979",
    archivePrefix = "arXiv",
    primaryClass = "gr-qc",
    doi = "10.1016/j.dark.2026.102508",
    journal = "Phys. Dark Univ.",
    volume = "54",
    pages = "102508",
    year = "2026"
}

@misc{Yan:2026ocf,
    author = "Yan, Chang-Xu and Mou, Zili and Tian, Yu and Zhang, Hongbao",
    title = "{Thermodynamics of Kerr-Newman-Bertotti-Robinson black holes from background subtraction}",
    eprint = "2611.12683",
    archivePrefix = "arXiv",
    primaryClass = "gr-qc",
    month = "11",
    year = "2026"
}

@misc{Wang:2026fdj,
    author = "Wang, Shangyun and Zhou, Xuan and Long, Fen and Chen, Songbai and Jing, Jiliang",
    title = "{Chaotic motion of particles in the Kerr-Bertotti-Robinson black holes}",
    eprint = "2612.04411",
    archivePrefix = "arXiv",
    primaryClass = "gr-qc",
    month = "12",
    year = "2026"
}

@article{Tangherlini1963,
  author = {Tangherlini, F. R.},
  title = {{Schwarzschild} field in {$n$} dimensions and the dimensionality of space problem},
  journal = {Nuovo Cimento},
  volume = {27},
  pages = {636--651},
  year = {1963},
  doi = {10.1007/BF02784569}
}

@misc{Zhou:2026tkm,
  author = {Zhou, Yu-Sen and Wu, Liang-Bi and Ji, Ming-Fei and
            Fu, Wen-Tao and Cao, Li-Ming and Cai, Rong-Gen},
  title = {Notes on {Kerr--Bertotti--Robinson} Spacetime},
  year = {2026},
  eprint = {2608.19136},
  archivePrefix = {arXiv},
  primaryClass = {gr-qc}
}

@article{Ovcharenko:2026ooh,
  author = {Ovcharenko, Hryhorii},
  title = {Investigation of global structure of
           {Kerr--Newman--Bertotti--Robinson} spacetime},
  journal = {Phys. Rev. D},
  volume = {114},
  number = {10},
  pages = {104045},
  year = {2026},
  doi = {10.1103/z77w-tld7},
  eprint = {2608.28265},
  archivePrefix = {arXiv},
  primaryClass = {gr-qc}
}

@misc{Zhou:2026fvj,
  author = {Zhou, Yu-Sen and Wu, Liang-Bi and Ji, Ming-Fei and
            Fu, Wen-Tao and Cao, Li-Ming and Cai, Rong-Gen},
  title = {Global structure and stability of
           {Kerr--Bertotti--Robinson} spacetime},
  year = {2026},
  eprint = {2609.07602},
  archivePrefix = {arXiv},
  primaryClass = {gr-qc}
}

\end{document}